\documentclass[conference,letterpaper]{IEEEtran}

\usepackage{booktabs}
\newcommand{\balance}{}
\IEEEoverridecommandlockouts

\begin{document}

\title{The Hub Is Not a Neutral Relay: What Commercial\\Matter Ecosystems Do With Administrative Authority}

\author{\IEEEauthorblockN{Kevin Desai}
\IEEEauthorblockA{Independent Researcher\\
Atlanta, GA, USA\\
ORCID: 0009-0003-3125-0547}}

\maketitle
\AddToHookNext{shipout/foreground}{\put(0.5\paperwidth,-0.45in){\makebox[0pt]{\parbox{0.86\paperwidth}{\centering\scriptsize
\copyright\ 2027 IEEE. Personal use of this material is permitted. Permission from IEEE must be obtained for all other uses, in any current or future media, including reprinting/republishing this material for advertising or promotional purposes, creating new collective works, for resale or redistribution to servers or lists, or reuse of any copyrighted component of this work in other works.}}}}

\begin{abstract}
Matter places every hub a user pairs inside the device's trust boundary: the hub holds fabric credentials and issues authenticated commands, so for a lock it can open a door. Certification tests conformance; it does not ask whether a hub should hold that power, and nothing requires a hub to give it up. We ask what commercial ecosystems do with that authority, and whether a device can keep full interoperability with the hub outside its trust boundary, at a cost acceptable on constrained silicon. The specification's interfaces answer only half of the first. A controller can read who its co-administrators are, but not what they may do: the device withholds their privilege and authentication mode. Reading the device's own storage instead, we measure two ecosystems, which differ in whether a removal is delivered at all. One defers it and applies it about forty seconds after the device is reachable again. The other holds two fabrics under separate certificate roots, only one of which its application ever names. Removed while the device was unreachable, once through each of its two removal options, it revoked neither fabric; both were still present when we last looked, at 71.8 hours. Removed while reachable, it revoked the named fabric and kept the unnamed one in all four trials. In the two trials we checked, the unnamed fabric still held full administrative privilege, though we never saw it used. Either way, the application reported the device removed. Authority also survives a complete change of Thread network, relayed by a border router belonging to a different administrator, so network isolation does not reduce privilege. We give the device a control path alongside the standard clusters rather than replacing them; a hub can delay commands on it but not forge them. It costs 20{,}212 bytes of flash and 3{,}584 bytes of RAM on an nRF52840 already 79.8\% full, and about 40\,ms per command. Implementation and data are openly available.
\end{abstract}


\section{Introduction}

Matter standardises the interoperable surface of a consumer device, and in doing so places every commissioned hub inside that device's trust boundary. Commissioning installs credentials that carry the same administrative privilege as the owner's own controller. For a lock, that means the hub can open a door; for a thermostat, that it can change a setpoint the occupant chose. The user trusts not one vendor but every ecosystem vendor whose hub they have added.

Certification does not narrow this. It tests conformance to the specification, and makes no claim about whether a hub, or the cloud behind it, should hold authority over the device. A certified device paired to a certified hub still obeys that hub if the hub is compromised.

Two questions follow, and the literature answers neither in full. First, what do commercial ecosystems do with that authority? How many fabric slots do they consume, do they release them, and what identity do they present? These are measurable properties of shipping systems. Second, can a device retain full ecosystem interoperability while removing the hub from its trust boundary, at a cost that is acceptable on constrained silicon?

The obvious way to answer the first is to ask the device through Matter's own interfaces, and it works only halfway. An unfiltered read of the fabric list gives a controller each co-administrator's root public key and vendor, fabric and node identifiers. The access-control list withholds their privilege and authentication mode, so the controller learns who they are but not what they may do. The specification therefore lets an administrator's privilege stay hidden from the other administrators of the same device. One ecosystem we measured holds two fabrics under separate certificate roots and presents them to the user as a single named service; an unfiltered read lists the second, but the vendor's application never names it, as Wang \emph{et al.}\ also found \cite{ndss25}.

\textbf{Contributions.} We show that Matter's interfaces disclose a co-administrator's identity but withhold its privileges, and give a controller-free method that recovers those privileges and cross-checks the administrator count (\S\ref{sec:blind}); measure fabric consumption and release across two commercial ecosystems, which differ in whether a removal is delivered at all (\S\ref{sec:two}, \S\ref{sec:unreachable}); show authority surviving a complete change of Thread network, relayed by infrastructure belonging to a different administrator (\S\ref{sec:network}); and report the cost of a portable signing component on two device types (\S\ref{sec:design}, \S\ref{sec:cost}). Implementation, harness and raw data are openly licensed with a DOI.

\section{Background and Related Work}

Matter defines manufacturer-specific extensions through Manufacturer Extensible Contexts, in which each item carries a source that is either standard, scoped, or a particular Manufacturer Code; a vendor-allocated code makes a manufacturer-defined cluster addressable without colliding with standard definitions \cite[\S7.20]{matter14}.

The mechanism for defining such a cluster is documented. Mangar \emph{et al.}\ \cite{mangar} give a reproducible template for defining a manufacturer-specific cluster in the open-source SDK and invoking it from a controller. They demonstrate it with the SDK's Linux microwave-oven application as the device, driven by a patched Home Assistant. They observe that published Matter research has emphasised measurement and ecosystem characterisation rather than extensions, and offer the template as enabling work. This paper is an instance of what it enables: we use the extension mechanism to carry a security mechanism on constrained hardware and report what it costs. We add evaluation, constrained hardware, cryptography and a commercial-ecosystem study, so the overlap is the mechanism alone.

Matter's trust model has been analysed, and the controller is the acknowledged weak point. Shashwat \emph{et al.}\ \cite{shashwat} examine the trust the specification places in the controller. Duttagupta \emph{et al.}\ \cite{duttagupta} analyse PASE and CASE formally, reporting low-entropy passcodes and weak key-derivation parameters; Genge and P\u{a}durean \cite{genge} report protocol vulnerabilities. These scrutinise commissioning and session establishment. Wang \emph{et al.}\ \cite{ndss25} study what follows commissioning, through the interfaces users see, on 11 devices from eight vendors. Apple Home hides a fabric it creates under the Apple Keychain vendor identifier, and a guest whom the owner removes keeps full control through that fabric; the CSA and Apple acknowledged the report. They study a guest's removal; we measure the owner removing the device itself, reachable and unreachable, read the surviving fabric's privilege on the device, and compare a second ecosystem.

Two standards released during this work bear directly on it. Aliro \cite{aliro} puts a lock credential in the user's phone or wearable and carries the unlock exchange to the reader over NFC, Bluetooth LE or ultra-wideband, so no hub sits in the unlock path at all; it addresses the credential a person presents at a door, whereas the component here addresses the network-side administrator for arbitrary privileged commands and is not specific to locks. Joint Fabric \cite{matter16} lets several authorised controllers co-administer one shared fabric, counting as a single slot and letting administrators be added and removed independently of devices; it changes how administrators are organised, and whether it changes what we measure --- an ecosystem actually releasing a credential it holds --- is open.

Two mechanisms bear on the interface gap of \S\ref{sec:blind} without closing it: Access Restriction Lists, an optional feature aimed at managed-device deployments rather than consumer homes, and Vendor ID Verification, which authenticates the vendor identifier an unfiltered read returns but says nothing about a fabric's privilege.

Matter is increasingly studied empirically \cite{wang,zegeye23,hassan}, and smart locks have their own literature \cite{ho}. A lock is the primary device under test because the consequences of misplaced trust are physical. Protecting payloads through untrusted intermediaries is an older idea, in JEDI \cite{jedi} and OSCORE \cite{oscore}, and appears inside a standards body in Zigbee Direct \cite{zigbeedirect}, which separates a tunnel service from a security service. That one ecosystem creates an additional fabric and leaves one behind on removal is reported in community issue trackers \cite{espissue}, and a removed guest's leftover fabric is known to keep control \cite{ndss25}; whether such a fabric expires or can be reclaimed has not been established.

\section{What Ecosystems Do With Authority}

Measurements were taken between 17 and 24 August 2026 against Matter SDK commit \texttt{1206d45d}; ecosystem behaviour comes from vendor software that changes without notice, which is why we report the window. The device under test is an nRF52840 running a Matter door lock over Thread.

\subsection{The Obvious Instrument Is Half-Blind}
\label{sec:blind}

The obvious instrument is a controller querying the device through Matter's own interfaces. Those interfaces answer part of the question and refuse the rest. The attribute \texttt{CommissionedFabrics} is not fabric-scoped: it returns the device's total administrator count to any fabric with view privilege. An unfiltered read of the fabric list likewise returns one descriptor per commissioned fabric, and each carries the fabric's identity in full: root public key, vendor and fabric identifiers, node identifier and label \cite{ndss25}. A fabric-filtered read, the default in \texttt{chip-tool}, returns only the reader's own entry. The access-control list withholds a co-administrator's privilege and authentication mode, returning both outside the valid range of their enumerations because the fields are omitted rather than populated. A controller can therefore learn how many administrators a device has and who they are, and nothing about what they may do.

We also read the device's own record. On boot the device emits one line per stored fabric, giving identity as well as count, and a reboot preserves non-volatile storage. This is controller-free, needs no cooperation from any ecosystem, and gives a second instrument that can be cross-checked against the fabric count. That matters: the two disagree during a deferred removal, and the disagreement is what revealed the behaviour in \S\ref{sec:unreachable}.

Establishing whether a fabric an ecosystem declined to release still carries administrative privilege required a firmware build reading the access-control list locally (\S\ref{sec:unreachable}); a co-administrator asking the same question over the air is told only that an entry exists.

\subsection{Two Ecosystems, Two Behaviours}
\label{sec:two}

Fabric capacity is bounded. The specification sets a floor of five and our build supports five. Two properties turn out to be distinct: how many slots an ecosystem occupies, and whether removal releases them.

\textbf{Ecosystem one (SmartThings, vendor identifier \texttt{0x110A})} consumes one slot. When it is removed through its application, the fabric record disappears, access-control entries return to zero, and the device returns itself to an uncommissioned state with no user-initiated factory reset.

\textbf{Ecosystem two (Apple Home)} consumes two, under distinct root public keys --- two separate certificate roots rather than one authority issuing twice. Their vendor identifiers are \texttt{0x1349} and \texttt{0x1384}, registered to Apple Inc.\ and Apple Keychain \cite{ndss25}; that field is supplied by the commissioner and stored without verification, so it is a label rather than an authenticated identity, and the second fabric's role is inferred from it rather than observed. Only the first carries the user-visible home name. A single consumer action took the device from one administrator to three.

\subsection{What Removal Does, and Whether Reachability Changes It}
\label{sec:unreachable}

Removal is the interesting case when an ecosystem cannot reach the device, because that is when the difference between reporting a removal and performing one becomes observable. We produced that condition by stopping the border router, leaving no IP path at all, and removed the device in each application. Table~\ref{tab:removal} summarises.

\begin{table}[!htbp]
\centering
\caption{Removal behaviour by ecosystem and by whether the device was reachable at the time.}
\label{tab:removal}
\small
\setlength{\tabcolsep}{3pt}
\begin{tabular}{@{}lll@{}}
\toprule
 & Ecosystem one & Ecosystem two \\
\midrule
Removal accepted, unreachable & yes & yes \\
Application reports removed & immediately & immediately \\
Released, unreachable & \textbf{yes}, $\approx$40\,s & \textbf{no}, either path \\
Released, reachable & yes & \textbf{partially}, 1 of 2 \\
Warning of residual state & lock credentials & \textbf{none} \\
Slots reclaimed on re-add & n/a & yes \\
Longest retention seen & n/a & \textbf{71.8\,h} \\
\bottomrule
\end{tabular}
\end{table}

Ecosystem one does not orphan the fabric; it retains the removal and delivers it once the device is reachable, so capacity is recovered. But the report of completion precedes the revocation: the device vanished from the application the moment the user confirmed, while the hub retained working credentials and used them roughly forty seconds later. The deferral lasts as long as the device is unreachable, and nothing in the interface indicates a revocation is pending.

Ecosystem two, removed while the device was unreachable, revoked nothing. Its removal prompt offers a choice of scope, one option naming the current home and the other naming \emph{all services}; we ran each once, and after settling, both fabrics remained in the device's non-volatile storage with the fabric count unchanged and both instruments agreeing. The two options are indistinguishable at the layer that decides who can operate the device. The device also continues advertising service records for both removed administrators, which the local border router propagates onto the LAN: a removed administrator need not remember where the device is, because the device is still publishing an invitation.

We bounded the retention from below. Sampling the device's fabric count every fifteen minutes for the first 23 hours 18 minutes after removal, with the device reachable throughout, we never saw the count fall below three; re-reading both instruments at 71.8 hours found both fabrics still present. This is not delayed delivery. Ecosystem one applies a deferred removal about forty seconds after the device returns; ecosystem two had the device reachable throughout the 23-hour series and applied nothing. The later reading is a point observation rather than a continuation of the series, but it is not weaker for that: both retained fabrics carry the same operational node identifiers recorded at removal, and a released fabric that was subsequently reacquired would carry a fresh one. Release and reacquisition is therefore excluded, and the device was never re-added to that ecosystem in the interval. The bound is still a lower one: we stopped watching, the device did not stop retaining, and nothing in the series trends toward release.

\textbf{Removed while the device is reachable, the ecosystem releases one of its two fabrics and keeps the other.} We ran this four times, each from the same starting configuration: one unrelated administrator, ours, after which the ecosystem was added through a commissioning window and took its usual two slots. Every removal produced exactly one \texttt{RemoveFabric}, always naming the Apple Inc.\ (\texttt{0x1349}) fabric; the Apple Keychain fabric and ours survived every trial, on both instruments.

\textbf{The surviving credential retains administrative privilege.} Persistence of a fabric record is not the same as retention of authority, so we measured the second. Reading the device's access-control list locally, in two trials, we found that the surviving fabric holds \texttt{Administer} under CASE --- the privilege our own commissioning fabric holds, on the same device, after the user removed the accessory. Asked over the air instead, the same device reports that entry with its privilege and authentication mode omitted (\S\ref{sec:blind}): a co-administrator learns an entry exists and cannot learn that it confers full administrative control.

The ecosystem can release a fabric, and does so promptly when it can reach the device, so the retention observed in the unreachable case is not an inability. What it does not do is release both. The surviving credential sits under the second root of trust, the one the application never showed separately (\S\ref{sec:two}), so a user who removes the accessory is told it is gone, sees the single service disappear, and is left with an independent administrator that the application never named.

Re-commissioning reclaims those retained fabrics rather than allocating new ones. One is replaced with a fresh operational node identifier and the other reused unchanged, so repeated add-and-remove cycles do not exhaust capacity. Slots are therefore not leaked. What is lost is the meaning of removal: between removal and any later re-add, an ecosystem the user believes is disconnected holds working administrative credentials, and nothing the user sees discloses it.

Release behaviour is therefore determined by the vendor, not by Matter. Neither ecosystem does anything the specification forbids, which is the point: nothing requires a removal to be delivered, so behaviour varies and a user cannot know which their device has. Access Restriction Lists constrain what a co-administrator may reach, but they are optional and orthogonal to whether a removal is honoured.

\subsection{Authority Survives a Change of Network}
\label{sec:network}

Fabric membership is a credential relationship established at commissioning and evidenced by CASE; Thread membership is network attachment. Matter is transport-agnostic by design, so the two are independent. We moved the device off the commercial hub's Thread network onto our own, without a factory reset. The device verifiably left, appearing as a child of our border router on a different channel and PAN.

Ecosystem one never lost control. Its application went on locking and unlocking the device, and capture at our border router shows its privileged traffic relayed by infrastructure belonging to a different administrator --- one it never selected and cannot inspect. Our SRP server advertises the hub's fabric record onto the LAN, which is how the hub locates the device at all.

Network isolation therefore does not reduce privilege, and any mental model in which ``the hub cannot reach my network'' implies otherwise is wrong. Nor is the consequence only the device owner's: our border router came to relay a third party's privileged traffic simply by advertising the record the specification tells it to.

\section{Removing the Hub From the Trust Boundary}
\label{sec:design}

The hub cannot be removed from the network without losing interoperability, which is the point of Matter. What a device can do is carry a second control path whose authenticity does not depend on the hub, and let the manufacturer decide which operations travel on it.

\textbf{Threat model.} We trust the device firmware and its keys, the client application and its keys, and Matter's own cryptography. We do not trust the hub or any relay between client and device: it may drop, delay, reorder, duplicate or replay datagrams, and may attempt to inject commands. Physical and supply-chain attacks, client-device compromise and traffic analysis are out of scope. The goals are command and state authenticity, and binding, so a signed message cannot be redirected to another device, command or session; recency is deliberately not among them (\S\ref{sec:limits}).

A manufacturer-specific cluster under a vendor-allocated code carries one command with an opaque octet-string payload in each direction. Matter models none of the payload's structure, and the signature means a relaying hub cannot forge or alter it; it can still read it, since the envelope is signed rather than encrypted, and confidentiality against the hub is out of scope. Requests are verified against a client key registered under physical presence --- required because every alternative is circular against a hostile hub, which commissioned the device and therefore holds both the setup passcode and the administrator role that would otherwise authorise registration. Presence does not stop the hub substituting a key in transit (\S\ref{sec:limits}). Responses are signed with the device's tunnel key. The signature covers a domain tag, direction, monotonic counter, cluster and command identifiers and a length-prefixed tunnel key, so a signed response cannot be replayed as a request, across commands, or against a different device; the counter's ceiling is persisted before acceptance, so a reboot can lose an acceptance but never a reservation. The wire format is in the released artifact.

The device's tunnel key is bound to its own Matter attestation certificate, so no out-of-band channel or vendor backend is needed to trust it. We chose Ed25519 in software over ECDSA P-256 with the part's cryptographic accelerator, inverting the usual advice and deciding by measurement: Ed25519 signs in 16.7\,ms and verifies in 23.2\,ms, faster on both operations, while enabling the accelerator costs 36{,}532 bytes of flash and makes Ed25519 unavailable. We did not measure reusing the P-256 implementation Matter already links for CASE, which would trade latency for flash.

\section{Implementation and Cost}
\label{sec:cost}

The component is a library and each device type a thin example application compiling the vendor's sources in place, so the upstream application is never modified. The device runs as a non-sleepy Minimal End Device; the vendor default is sleepy, with a polling floor near 2.3\,s that would make any latency figure a measurement of the poll interval. Flash is the binding constraint: the unmodified application already consumes 777{,}388 of 974{,}698 bytes. Each row of Table~\ref{tab:footprint} is a separate build of the released artifact, selected by a compile-time option, so any row can be reproduced rather than only the total.

\begin{table}[!htbp]
\centering
\caption{Footprint by build stage, door lock on nRF52840.}
\label{tab:footprint}
\begin{tabular}{lrr}
\toprule
Build & Flash & RAM \\
\midrule
Base application                       & 777{,}388\,B (79.76\%) & 163{,}868\,B \\
+ tunnel cluster, transport only       & 778{,}196\,B (79.84\%) & 164{,}444\,B \\
+ signing, identity, replay, binding   & 796{,}008\,B (81.67\%) & 166{,}428\,B \\
+ client authentication (complete)     & \textbf{797{,}600\,B (81.83\%)} & \textbf{167{,}452\,B} \\
\bottomrule
\end{tabular}
\end{table}

The complete mechanism costs 20{,}212\,B of flash and 3{,}584\,B of RAM.

\textbf{The same cost holds on a second device type.} We ported the component to a light bulb, a different device class running as a Full Thread Device rather than a Minimal End Device, on a base application 21\,KB larger. Nothing in the library changed, and every flash increment is identical: $+808$\,B for the transport, $+17{,}812$\,B for signing, $+1{,}592$\,B for client authentication.

RAM matches at every step but the first, where the linker's region figures differ by 64\,B while the component's static allocation, 2{,}273\,B, is identical in both images. Byte-identical increments are what determinism produces from the same sources, toolchain and instruction set, so this is a portability \emph{check} rather than evidence of an invariant; establishing that would need a different part or optimisation level. The budget does not transfer: the bulb reaches 84.00\% of flash because a Full Thread Device links routing code a Minimal End Device omits.

Signing costs about 40\,ms per command. Each of six conditions, three paths each signed and unsigned, ran 1{,}000 exchanges, with signed and unsigned interleaved over one established session, so discovery and session setup are excluded and drift cannot correlate with treatment; we report medians. The signed increment is $+41.35$\,ms, 95\% CI $[40.69, 42.00]$, through a commercial hub and $+40.35$\,ms, 95\% CI $[39.64, 41.07]$, through a border router we control, against 39.9\,ms for sign and verify measured on the device's own cycle counter. There were no errors in 6{,}000 exchanges. The replay counter persists a reserved ceiling once per 64 commands, so no flash write falls on the common path.

Unsigned medians decompose the round trip: 29\,ms over a direct BLE link, 90\,ms through our own border router, 103\,ms through the commercial hub. The 13\,ms between the last two is an \emph{upper bound} on hub overhead, not an isolated measurement. The conditions differ in border-router hardware, radio channel and link margin, and relocating the device alone moved the median by 6\,ms. Most of the round trip is Matter over Thread, not the hub.

\section{Discussion and Limitations}
\label{sec:limits}

\textbf{The sample is two ecosystems.} They differ in whether a removal is delivered, which is what the claim needs, but no typicality is implied, and two further commercial ecosystems are future work.

\textbf{We did not observe the credential being used.} A 36-minute border-router capture, validated against known traffic first, recorded no traffic at all; that null does not distinguish an ecosystem that has stopped from one with nothing to ask, because removing the accessory also removes every user action that would prompt contact. Ecosystem one's result is stronger precisely because its application went on operating the device.

\textbf{We bounded retention from below only.} The retained fabrics were still present after 23 hours 18 minutes of observation and still present when re-checked at 71.8 hours. We did not establish whether they ever expire, and every figure we report is bounded by when we stopped looking.

\textbf{We cannot distinguish a defect from a design choice.} The credential is retained whether the ecosystem intends it or has failed to deliver a removal it accepted. The consequence for the user is the same, and that is what we claim.

\textbf{Trial counts, and one outlier.} The reachable condition is four trials with one outcome; each unreachable removal path is a single trial. One earlier reachable removal, not instrumented at the device end, instead left the device holding no fabrics --- including ours --- after which the fabric-table delegate factory-reset it, as it does whenever the fabric count reaches zero. It has not recurred in four subsequent trials and we report it as unexplained rather than as a competing account. Between trials the start state was restored by removing fabrics with our own controller rather than by factory-resetting the device, because recovering our own fabric afterwards would need Bluetooth commissioning that our controller does not support; accumulated device state is therefore not excluded.

\textbf{The device under test is uncertified.} It commissions with test attestation credentials under vendor identifier \texttt{0xFFF1}, accepted by both ecosystems behind an uncertified-device warning. We expect the findings to transfer to certified products --- fabric-sensitive suppression is a specification property, and release is ecosystem removal logic with no observed dependence on attestation outcome --- but we could not test a certified device.

\textbf{What the signed path does not cover.} A commissioned administrator keeps whatever the device's standard clusters grant it, which on a lock includes operating it. Withdrawing that would mean restricting standard-cluster access for ecosystem fabrics, at the cost of the interoperability the mechanism exists to preserve; the manufacturer chooses which operations to expose only through the signed path. The mechanism also assumes a maker shipping its own client application, and does nothing for a device driven solely through third-party applications.

\textbf{Three residual gaps in the mechanism.} A monotonic counter stops a captured command being accepted twice but does not establish recency: a relay that withholds a signed command and delivers it later still produces a valid, in-order acceptance. We chose it over a device-issued challenge because the extra round trip measured about 250\,ms, roughly six times the signing cost. And binding the tunnel key to the attestation certificate shows the peer is a genuine device of the expected product, not that it is the user's, so a hostile hub could substitute another genuine unit; a short key fingerprint checked at setup closes that and is specified but unimplemented. The third is in registration. Physical presence opens the window, but the registration message still travels through the hub, and during that window a hostile hub can drop the client's key and register its own. The device answers with the key it stored, signed with its tunnel key, so the client detects the substitution but cannot prevent it; prevention needs the client's key to reach the device over a path the hub does not relay, such as a direct link at setup.

\textbf{Single SoC, and one transport family.} No Wi-Fi or Ethernet transport was measured, and Matter over Wi-Fi would plausibly shift the latency attribution.

\section{Conclusion}

Every hub a user adds becomes an administrator, certification does not speak to that, and the specification's interfaces disclose who the administrators are but not what they may do. Once a controller-free instrument closes that gap, the ecosystems diverge. One defers a removal it cannot deliver and applies it about forty seconds after the device returns. The other released nothing when it could not reach the device, in one trial on each removal path. When it could, it released one of its two credentials in all four trials and kept the one under its second root, which it never showed the user in the first place. Either way, it reported the device removed, and the device went on advertising for the administrators the ecosystem claimed to have dropped. Authority also survives a complete change of network, relayed by infrastructure belonging to someone else.

A control path the hub cannot forge costs 20{,}212 bytes of flash, 3{,}584 bytes of RAM, and about forty milliseconds per command. Its flash cost is identical to the byte on a second device type, and it is affordable because the hub accounts for at most about an eighth of the round trip.

\section*{Artifact Availability}

Implementation, measurement harness and all raw data are available under Apache-2.0 with a DOI \cite{artifact}. The figures in this paper were measured on version 1.1.0. Version 1.2.0 fixes two paths that failed open when flash storage failed, in the replay guard and in client-key registration, both reported by F. Zohdi; it adds 88\,B of flash to the complete lock build and leaves RAM unchanged.

\balance

\IEEEtriggeratref{5}

\end{document}